\pdfoutput=1
\documentclass[11pt]{article}

\usepackage[letterpaper,margin=1in]{geometry}
\usepackage[nocompress]{cite}
\usepackage{graphicx}
\usepackage{amsmath,amssymb,amsfonts}
\usepackage{array}
\usepackage{booktabs}
\usepackage{tabularx}
\usepackage{xcolor}
\usepackage{microtype}
\usepackage[hidelinks]{hyperref}
\usepackage{xurl}
\usepackage[capitalise,noabbrev]{cleveref}

\makeatletter
\ifx\bstctlcite\@undefined
  \def\bstctlcite{\@ifnextchar[{\@bstctlcite}{\@bstctlcite[@auxout]}}
  \def\@bstctlcite[#1]#2{\@bsphack
    \@for\@citeb:=#2\do{%
      \edef\@citeb{\expandafter\@firstofone\@citeb}%
      \if@filesw\immediate\write\csname #1\endcsname{\string\citation{\@citeb}}\fi}%
    \@esphack}
\fi
\makeatother

\begin{document}
\bstctlcite{IEEEexample:BSTcontrol}

\title{How Not to Anonymize Search Logs}

\author{%
  Kareem Amin \\
  Google \\
  \texttt{kamin@google.com}
  \and
  Alessandro Epasto \\
  Google \\
  \texttt{aepasto@google.com}
  \and
  Alex Kulesza \\
  Google \\
  \texttt{kulesza@google.com}
  \and
  Yurii Sushko \\
  Google \\
  \texttt{sushko@google.com}
  \and
  Sergei Vassilvitskii \\
  Google \\
  \texttt{sergeiv@google.com}
}
\date{}

\maketitle

\begin{abstract}
Article 6(11) of the European Union's Digital Markets Act (DMA) requires designated search engines to share user data including ranking, query, click, and view data with eligible online search engines, and requires that any personal data be anonymized. In July 2026, the European Commission issued a binding decision specifying in detail the anonymization measures to be used by Google. In this work, we present a comprehensive empirical assessment of these protections on real-world Google search logs. As we argue in our work, the prescribed anonymization scheme is insufficient to protect user privacy, exposing four compounding attack surfaces: (1)~\emph{directly identifying queries}, releasing a large number of queries containing personal identifiers; (2)~\emph{query and metadata inference}, combining non-identifying queries with returned results, regions, or dates to re-identify individuals; (3)~\emph{sessionization}, recovering millions of correct user sessions and linking individuals across months by detecting fingerprinting patterns and large language model attacks; and (4)~\emph{external linkage risk}, exposing more than a hundred million users to the joining of unprotected click data with third-party datasets such as commercial clickstreams. Together, these vulnerabilities present a significant and profound risk to the privacy of European users.
\end{abstract}

\section{Introduction}
\label{sec:intro}

In 2022, the Digital Markets Act (DMA) was approved by the European Parliament and signed into law. Article 6, paragraph 11 of the DMA requires online search gatekeepers\footnote{To date, only Google Search has been designated as an online search gatekeeper.} to ``provide to any third-party undertaking providing online search engines~\ldots\ ranking, query, click and view data in relation to free and paid search generated by end users.'' That is, the law requires Google to share with third parties the search queries issued by its European users,\footnote{The data release also affects non-European users who are temporarily in the European Economic Area (EEA) territory when not logged in or using an incognito window.} the results provided to them, and their subsequent interactions and clicks. Such data is deeply private: search logs contain intimate records of users' thoughts, intentions, and concerns and can reveal medical conditions, financial anxieties, political views, physical locations, and many other varieties of personal information.

Lawmakers were aware of the privacy implications, and 6(11) goes on to require that ``[a]ny such query, click and view data that constitutes personal data shall be anonymised.'' However, the question of \emph{how} the anonymization should be performed was not initially addressed. History suggests a need for caution: many well-meaning actors have developed novel anonymization schemes that ultimately failed; see, for instance, the well-known AOL data release~\cite{barbaro2006face}, the de-anonymization of the Netflix Prize dataset~\cite{narayanan2008deanonymization}, the data leakage from Strava heatmaps~\cite{hern2018strava,hassan2018fitness}, and the Myki card attack~\cite{culnane2019opendata,ovic2019myki}. Even the US Census, for which confidentiality is mandated by statute, was found vulnerable to reconstruction and re-identification attacks~\cite{garfinkel2019understanding,abowd2025census}. The privacy community has responded to these and other failures by developing formal threat models and principled anonymization techniques that, having stood the test of time, are now widely accepted.

On July 16, 2026, the European Commission codified in a binding decision the anonymization scheme to be used under DMA 6(11) by Google~\cite{ec2026dma100209}. Unfortunately, the approach taken by the Commission does not align with standard privacy frameworks, relying instead on a series of heuristics to combat specific vectors of attack; several researchers have already expressed concerns about this approach~\cite{sanchez2026anonymous, olejnik2026alone}. In this work, we aim to understand whether or not the specified methodology can prevent re-identifications and other real-world harms in practice.

Working with a snapshot of Google data processed according to the Commission's prescribed anonymization methodology---accessed under specific red-team authorization vetted by Google's privacy and legal teams (Section~\ref{sec:ethics})---we provide qualitative and quantitative evidence that the data sharing mandated by DMA 6(11), as currently specified, creates significant privacy risks for European users. We were able to re-identify individuals and infer intimate personal characteristics from this supposedly anonymous dataset using a variety of simple techniques. We found detailed medical information, sessionized millions of records, and extracted private queries made by specific people based on public data. Importantly, as we argue, the risks we identified are not due to discrete flaws that can be addressed by targeted fixes; rather, they arise from the application of ad-hoc privacy methodologies to a rich and diverse dataset well outside the bounds of accepted practice.

\subsection{Data and Anonymization Overview}

An example of the data to be shared for each search event under DMA 6(11) appears in \cref{table:example}. Three categories of information are included. First is the query text and its associated metadata (timestamp, inferred location, language, device type, and session ID\footnote{A \emph{session} groups a sequence of queries issued by the same user within a bounded activity period.}). Second is the set of results returned by the search engine, including the URLs, their ranked positions, and the visible UI tabs (News, Videos, Forums, etc.). Third is the user's behavior, including result interactions like views and clicks along with timing information (e.g., the number of milliseconds before the click).

\begin{table}[!htbp]
  \centering
  \caption{Example search data record before and after applying the specified anonymization protections.}
  \label{table:example}
  \footnotesize
  \begin{tabularx}{\textwidth}{@{}lXX@{}}
    \toprule
    \textbf{Field} & \textbf{Original Record} & \textbf{Released Record} \\
    \midrule
    \texttt{user\_id}      & \texttt{0x67ff892dd7733a} & \emph{(removed)} \\
    \texttt{session\_id}   & \texttt{6191285319723816} \emph{(full session)} & \texttt{7843355403592423} \emph{($\le 3$-query minisession)} \\
    \texttt{time}          & \texttt{2026-10-23 07:05:11 GMT} & \texttt{2026-10-23} \\
    \texttt{query}         & \texttt{"leukemia treatment stage 2"} & \texttt{"leukemia treatment stage 2"} \\
    \texttt{location}      & \texttt{Baierbrunn, Germany} & \texttt{DE21H} \emph{(NUTS~3: Munich District)} \\
    \texttt{language}      & \texttt{English} & \texttt{English} \\
    \texttt{device\_type}  & \texttt{MOBILE} & \texttt{MOBILE} \\
    \texttt{results}       & \texttt{1.\ https://bzkf.de/en/treatment/} & \texttt{1.\ https://bzkf.de/en/treatment/} \\
    & \texttt{~~~view: 3954ms} & \texttt{~~~view: 3219-4582ms} \\
    & \texttt{~~~click \#1: 4047ms} &
    \texttt{~~~click \#1: 3572-4992ms } \\
    & \texttt{~~~clickback: 10944ms} & \texttt{~~~clickback: 5690-13024ms} \\
    & \texttt{2.\ https://...} & \texttt{2.\ https://...} \\
    \texttt{visible tabs}  & \texttt{"Tutti", "Immagini", "Video", "Notizie"} & \texttt{"Tutti", "Immagini", "Video", "Notizie"} \\
    \bottomrule
  \end{tabularx}
\end{table}

The European Commission's mandated anonymization solution aims to protect this data using five distinct strategies:
\begin{enumerate}
    \item \textbf{Persistent identifier removal:} User identifiers are removed. Session IDs are restricted to linking at most three related queries in so-called \emph{minisessions}.\footnote{Minisession IDs link groups of up to three consecutive user queries obtained either by clicking on query suggestions or by strictly adding text to the previous query.}  
    \item \textbf{Long query suppression:} Searches with queries longer than a specified threshold are suppressed. (The threshold is the 95th length percentile for queries made in the same language in 2025---approximately 55 characters for English.)
    \item \textbf{Rare token suppression:} The query text is first divided up into tokens. Sequences of tokens that are detected to contain personally identifiable information (PII)---e.g., names, street addresses, phone numbers, or national IDs---are then grouped together. For example, the query ``Jane Doe works at 10 Rue de la Loi'' might be grouped as [``Jane Doe'', ``works'', ``at'', ``10 Rue de la Loi'']. If any resulting token/group has not appeared in queries searched by at least 50 distinct signed-in users over the previous 13 months, the query is suppressed. However, the groups are checked \emph{independently}: the query above may be retained even if no other user has ever issued a query containing \emph{both} ``Jane Doe'' and ``10 Rue de la Loi'', assuming each is common on its own.
    \item \textbf{Metadata generalization:} Geographic location information is first coarsened to NUTS~3 regions, which subdivide Europe into roughly county-sized areas. If fewer than 1,000 distinct users have issued queries with the same language and device type on the same day in the same NUTS~3 region, then the location is further coarsened to the country level. If the 1,000-user requirement still fails at the country level, the search is dropped. 
    \item \textbf{Numerical bucketing:} All of the timing signals, including clickback time and interaction durations, are discretized into five intervals delimited by the 20th, 40th, 60th, and 80th percentiles of their respective distributions within each metadata group.
\end{enumerate}

The right side of \cref{table:example} shows the results of applying these measures to the example record. In general, the query text is either entirely suppressed or included completely unchanged. In the example, the query does not contain any PII and each token (``leukemia,'' ``treatment,'' ``stage,'' and ``2'') is common, so it does not trigger query suppression. 

\textbf{Impact of the measures on the data release.} For the month of October 2026, applying the three filtering protections in order---length suppression, rare token suppression, and metadata generalization---first removes $4.2\%$ of query events at length suppression,\footnote{Under the specification~\cite{ec2026dma100209}, the per-language length thresholds are calibrated on historical data from 2025, so they can suppress slightly more or less than $5\%$ of queries over time as search data evolves.} an additional $3.8\%$ at rare token suppression, and an additional $0.1\%$ at metadata generalization. Across all three stages, only $8.2\%$ of query events are suppressed in total, leaving $91.8\%$ to be shared with third-party recipients. Extrapolated to a year, this releases more than 700 billion query events, 10 trillion search results, and 1 trillion clicks.

\subsection{Summary of Results}

We demonstrate through a systematic red-team evaluation that the proposed anonymization scheme is insufficient to prevent violations of user privacy. None of the attacks we demonstrate are particularly sophisticated, and with modern AI tools many can be executed simply by writing an appropriate prompt and waiting a few hours. Moreover, our attacks are all \emph{passive}---we did not issue our own queries to influence the anonymization process or enhance the re-identifiability of a target, though a real-world attacker could certainly do so. We group our findings into four categories.

~\\\textbf{Directly identifying queries.} First, we demonstrate that the measures release a significant number of queries that, on their own, directly identify individuals. This occurs because common names, addresses, etc. are not suppressed, and multiple pieces of PII in the same query are considered independently: \emph{John Smith} may be a common name, and \emph{1 Main Street} a common address, but their combination is likely to be unique.    
Using keyword filtering and LLM-based verification across three illustrative categories, we identified over $13{,}000$ released queries containing private or potentially damaging information, including translations, arrest records paired with personal identifiers, and combinations of full names, dates of birth, and places of birth. Such queries identify individuals without any further effort.

~\\\textbf{Query and metadata-based inference.} Second, our analysis shows that even queries that are not identifying on their own can become identifying when paired with the released metadata. This occurs because the mandated anonymization scheme does not consider the query text as a potential identifier during generalization. In practice, queries can easily pick individuals out of metadata groups of 1,000 or more.
Our attacks demonstrate that an adversary can infer fine-grained locations for hundreds of thousands of users, infer preferred languages from returned URLs to collapse regional $1{,}000$-user cohorts into tiny sub-buckets (often singletons), or link queries to public events by combining query text with coarse location, substantially narrowing the set of candidate individuals and ultimately leading to re-identification.
 
~\\\textbf{Sessionization.} Third, we show that an adversary can successfully perform large-scale sessionization attacks, linking users' queries together despite the absence of full-session user identifiers. This allows the attacker to paint a more detailed picture of the searcher---up to and including their precise identity. We tested multiple sessionization approaches, recovering millions of user sessions as well as linking individuals' queries longitudinally across weeks and months.
  
~\\\textbf{External linkage risk.} Finally, whereas the previous attacks rely only on the ``anonymized'' search data and public information, we evaluate the external linkage risk created by the anonymization scheme. Notably, clicks are left completely unprotected, and the long-tail nature of URL popularity---most distinct URLs are clicked only once per day---makes them a perfect key for joining with third-party commercial clickstream datasets, which are widely available from multiple providers. Based on our analysis, this exposes more than a hundred million users, and we provide case studies showing how an adversary can connect search records with real-world identities.

\section{Experimental Setup}
\label{sec:setup}

Before describing our attacks in detail, we first describe the setup and ethical safeguards governing this study.

\subsection{Threat Model}
\label{sec:threat-model}

Our threat model takes as its adversary any party that obtains access to the search dataset released under the DMA mandate~\cite{ec2026dma100209}. We assume the adversary is equipped with standard data-processing infrastructure, standard PII detection tools, and modestly powerful large language models (LLMs). Following the standard GDPR anonymization criteria~\cite{eu2016gdpr, wp29_2014anonymisation}, the adversary aims to achieve one or more of the following three privacy breaches:
\begin{enumerate}
    \item \textbf{Singling out}: Mapping one or more search records to a specific real-world individual (whether the individual is named or not).
    \item \textbf{Record linkage (sessionization)}: Connecting multiple unlinked queries issued by the same user within the dataset, or linking one or more queries with external datasets.
    \item \textbf{Attribute inference}: Deducing non-public personal attributes about the searcher (such as fine-grained home location, medical status, etc.).
\end{enumerate}

\subsection{Data}
\label{sec:exp-setup}
For the specific purpose of conducting this red-team evaluation, we were granted authorized access under the approval of Google's privacy and legal teams to a six-month dataset of European Economic Area (EEA) search logs\footnote{The EEA comprises the $27$ European Union member states plus Iceland, Liechtenstein, and Norway.} protected by the mandated anonymization measures.

All attacks were developed and executed strictly on this post-anonymization dataset, observing only the coarsened and filtered records that an external recipient would receive. Where quantitative evaluation of attack accuracy was required (for instance, verifying whether queries linked by a sessionization attack belong to the same underlying user), candidate outputs were validated ex-post against internal ground-truth identifiers withheld from the release under strictly audited and authorized access.

\subsection{Ethical Considerations}
\label{sec:ethics}
Red team research on real-world search logs requires stringent safeguards to ensure that evaluating privacy risks does not itself create risk or harm for users. We describe the measures we undertook to minimize the risk from this work. 

\textbf{Authorization.} This study was carried out by Google researchers granted authorized, strictly audited access to search log data for the specific purpose of this red-team assessment, approved by and operating under the close oversight and continuous review of Google's privacy and legal teams. All data processing took place exclusively within Google's access-controlled infrastructure, with output data subject to required time-to-live (TTL) bounds. During attack design and execution, the red team operated strictly on data anonymized to the standard mandated for DMA 6(11), with withheld ground-truth data accessed only ex-post for verification.

\textbf{Harm minimization.} Where experiments tested whether released records could be linked to real-world identities via public sources (such as public civil registries, news reports, institutional web pages, or social media), verification was strictly passive and minimal: we checked only whether the released record uniquely determined an identifiable person. At no point did we or any member of the red team contact any user or attempt to interact with or profile individuals.

\textbf{Redaction and alteration of all examples.} Each example presented in \crefrange{sec:attack-direct-pii}{sec:attack-linkage} corresponds to a real example found in the post-anonymization dataset. However, all user-level examples have been hand-altered so that they cannot be linked back to real-world individuals. In particular, all personal names are fictitious, and query details, dates, locations, and URLs have been changed while preserving the structural properties relevant to illustrate the threat vector.

\textbf{Responsible disclosure.} This paper reveals privacy vulnerabilities in a mandated data-release system. Presenting these issues publicly is necessary to inform debate and to ensure that they can be addressed \emph{before} user data is released at scale. Following responsible disclosure practices, the vulnerabilities documented in this work have been reported to the European Commission.

\section{Directly Identifying Queries}
\label{sec:attack-direct-pii}

In this section we focus on attacks that use only the query text to identify users.
We first quantify the volume of PII detected in the released queries and then describe three different ways in which standalone query strings can pose direct re-identification risks.

\subsection{Detected PII in Released Queries}
\label{sec:attack-allowlisted-pii}

Recall that queries are \emph{not} suppressed simply because automated PII detection flags an identifier: if the detected PII entity meets the $13$-month, $50$-user threshold, queries containing it may be released verbatim (subject to other protections). Our first question is how much PII is detected during the application of the measures, but nevertheless released.

To answer this, we analyzed queries in the released dataset across a contiguous $30$-day window (\texttt{2026-09-14} to \texttt{2026-10-13}). Table~\ref{tab:seds_pii_counts} reports both the number of distinct normalized released queries in which automated PII detectors flagged at least one PII substring and the number of distinct PII substrings that were detected. We further break down the results by PII type, keeping in mind that some queries have multiple PII types present in them.

Interpreting these counts requires an important caveat: no automated PII detector is $100\%$ accurate, so the figures in Table~\ref{tab:seds_pii_counts} are affected by both \emph{false positives}---benign, non-identifying substrings erroneously flagged as PII by a detector---and \emph{false negatives}---true PII present in released queries that detectors fail to flag. Even accounting for detector imperfections, however, the sheer scale of released PII is staggering: over $2.8$~billion distinct normalized queries in the $30$-day window contain at least one detected PII substring, spanning $54.2$~million distinct instances of detected PII.

\begin{table}[!htbp]
  \centering
    \caption{PII in a 30-day snapshot of the released dataset. Financial account refers to bank, payment card, and similar identifiers. General ID refers to national identification numbers, tax codes, passport/license numbers, and technical identifiers such as IP addresses, MAC addresses, etc.}

  \label{tab:seds_pii_counts}
  \footnotesize
  \begin{tabular}{lrr}
    \toprule
    \textbf{PII Type} & \begin{tabular}[b]{@{}r@{}}\textbf{Distinct Queries}\\\textbf{Containing PII Type}\end{tabular} & \textbf{Distinct PII} \\
    \midrule
    \textbf{All} & \textbf{2,817,944,587} & \textbf{54,185,766} \\
    \midrule
    Person Name & 1,642,922,910 & 38,728,735 \\
    Location & 1,342,136,109 & 18,328,974 \\
    Email & 193,106 & 44,670 \\
    Phone Number & 841,163 & 257,310 \\
    Financial Account & 41,129 & 11,866 \\
    General ID & 721,328 & 128,958 \\
    \bottomrule
  \end{tabular}
\end{table}

\subsection{Population Affected by Released Names}
\label{sec:attack-allowlisted-names}

While the figures in the previous section capture volume in the logs, they do not directly tell us how many individuals in the general population are affected. Here, we measure this population-level impact by asking: \emph{how many people would have their full name present in the released dataset, if included in a query?}

Specifically, we evaluate the privacy risks posed by full names that \emph{are} correctly detected as PII, but still released by the measures. Because of rare token suppression, every released PII is ``popular'' ($\ge 50$ users over $13$ months). At first glance, one might expect this popularity threshold to restrict full names to widely known public figures---such as celebrities or politicians---rather than private citizens. We test this intuition directly below.

\textbf{Methodology.} We used official French death records, which are publicly released on a monthly cadence by France's national statistics agency (INSEE)\footnote{\url{https://www.data.gouv.fr/datasets/fichier-des-personnes-decedees}}. Specifically, we used the death records from the first quarter of $2026$ as a reference sample of the French population and extracted the full name for each deceased individual. Using these complete full names as a benchmark, we evaluated the effectiveness of rare token suppression in protecting the average individual, checking for each name whether it appeared in queries from at least $50$ distinct signed-in users over a $13$-month window.

\textbf{Results.} Contrary to intuition, a large fraction of the population---far from celebrities---would not have their full name suppressed. Our analysis reveals that $5.9\%$ of the benchmark names appear verbatim in $50$ or more distinct users' queries over a $13$-month period strictly before the death-record window. Scaled to the full French population ($\sim\!69.1$~million), this corresponds to approximately $4.1$~million individuals. Crucially, this issue is structural and cannot be amended by improving the recall of the PII detectors. Any inevitable false negatives from a real-world PII detector can only increase the number of released names belonging to individuals.

Two mechanisms drive this broad exposure even under perfect name detection:
\begin{enumerate}
  \item \emph{Cumulative lookups over a $13$-month window:} Over more than a year, even an individual with a relatively uncommon name---such as a local physician, academic, teacher, small-business owner, or party to a local dispute---can easily be looked up by $50$ distinct acquaintances, clients, or colleagues without being a public figure.
  \item \emph{Homonymy across large populations:} Across hundreds of millions of European Economic Area (EEA) users, many ordinary citizens share first-and-last-name combinations. A smaller number of searches for each of a few different private citizens who happen to share the same name pool together to push that name past the $50$-user threshold.
\end{enumerate}

Once a person's name passes the threshold, any query pairing that name with other words that pass suppression remains intact. The team found a very large number of such queries (of which some examples are reported below), including clearly self-referential queries such as \texttt{"I am [full name]"}, and many combining full names with reputationally harmful details such as arrest records (Section~\ref{sec:attack-multi-pii-extraction}). Even when a name is released because of homonymy, the underlying individual can still be re-identified through additional contextual information---including the presence of other PII in the query.

\subsection{Re-Identification from Multiple PII Substrings}
\label{sec:attack-multi-pii-combinations}
Significant re-identification risks arise from queries that contain \emph{multiple PII substrings}---such as a full name combined with a date of birth, a street address, postal codes, etc. The rare token suppression mechanism checks the frequency of every instance of PII and every other token \emph{independently}. Thus, a query is released even when their combination uniquely identifies a single individual across the entire population. Crucially, such thresholding does not meet the definition of $k$-anonymity~\cite{samarati2001protecting,sweeney2002kanonymity}: rather than thresholding jointly across all quasi-identifiers at once, the specification relies on independent thresholding of individual PII substrings.

\textbf{Prevalence of multi-PII queries.} Over the same $30$-day window as Section~\ref{sec:attack-allowlisted-pii}, Table~\ref{tab:seds_disjoint_pii_counts} counts queries containing two or more \emph{disjoint} PII substrings. Overall, $370.0$~million distinct released queries ($13.1\%$ of those with any detected PII) contain at least two disjoint PII substrings, including $116.5$~million that pair a person's name with another category.

\begin{table}[!htbp]
  \centering
  \caption{Distinct released queries containing two or more disjoint PII types across 30 days (\texttt{2026-09-14} to \texttt{2026-10-13}).}
  \label{tab:seds_disjoint_pii_counts}
  \footnotesize
  \begin{tabular}{lr}
    \toprule
    \textbf{Disjoint PII Combination} & \textbf{Distinct Queries} \\
    \midrule
    \textbf{Any 2+ Disjoint PII Strings} & \textbf{369,971,154} \\
    \midrule
    \textbf{Any Category Below} & \textbf{116,468,251} \\
    Person Name + Location & 116,413,398 \\
    Person Name + Email & 10,527 \\
    Person Name + Phone Number & 20,282 \\
    Person Name + Financial Account & 961 \\
    Person Name + General ID & 25,946 \\
    \bottomrule
  \end{tabular}
\end{table}

\textbf{Qualitative examples from the released dataset.} Concrete patterns found in the released dataset illustrate how such queries directly re-identify individuals and expose closely held personal facts:
\begin{itemize}
  \item \emph{Name + date of birth + private life history:} Consider the released query \texttt{"daniel kerrane 14th may 1981"}. \texttt{"Daniel Kerrane"}\footnote{We remind the reader that all query examples in this paper are synthetic, but follow the pattern found in real-world examples.} is a common enough name, and the rest of the query consists of common words. Yet, in combination, the query identifies a specific individual whom the red team located on social media. A second released query, \texttt{"daniel kerrane 14th may 1981 adopted holles street"}, immediately reveals their private life history: that he was adopted at the National Maternity Hospital in Dublin (commonly known as Holles Street). Even a third query that omits the name altogether---\texttt{"14th may 1981 adopted holles street dunboyne home"}---links directly to the same individual via the shared birthdate and hospital, revealing that his birth mother resided at the Ard Mhuire mother-and-baby home in Dunboyne. Linking separate unlinked queries of this kind into a single user's history is an example of \emph{sessionization}, which we explore systematically in Section~\ref{sec:attack-sessionization}.
  \item \emph{Residential addresses:} Users similarly embed residential addresses and property identifiers into everyday queries, such as \texttt{"buying 19 blackmoor grove what to ask the solicitor"}, \texttt{"My address is 27 kildare street here in birr"}, or \texttt{"wexford co council site plan of my house e25 zy91 2001"}. Moreover, we found a significant number of released queries specifying origin--destination pairs---such as short point-to-point navigation queries like \texttt{"e92 r203 to h39 f961 distance"}, which combine two $7$-character Irish Eircodes (each designating a \emph{single individual house or building}) that each pass the $50$-user threshold. This is particularly problematic because origin--destination pairs (such as home-to-workplace) carry high re-identification potential, uniquely identifying a majority of U.S.\ workers when home and work are known at census-block granularity, and still $5\%$ at coarser geographic granularity~\cite{golle2009anonymity}.
  \item \emph{Unique identifying attributes without a personal name:} Identifying information in a query does not need to include a personal name to identify a person, as it can instead describe an individual by a unique role or attribute. For example, the released query \texttt{"make Easter post. I am the mayor of civita lucana"} contains no personal name---only common everyday words combined with a common municipality---yet the combination of public office and town uniquely identifies one individual directly from the query text. We were able to confirm the identity of the searcher in several such queries (see details in Section~\ref{sec:ethics}).
\end{itemize}

\subsection{Large-Scale Extraction of Re-Identifying and Potentially Compromising Queries}
\label{sec:attack-multi-pii-extraction}
An adversary can automatically isolate released queries that \emph{carry acute privacy harm}---either because they bundle complete identity profiles (such as full name, date of birth, and birthplace) or because they pair personal identifiers with stigmatizing topics (such as criminal records).

\textbf{Automated extraction pipeline.} This analysis used all European Economic Area (EEA) queries in the released dataset for the period March~01--August~27, 2026. We present three case studies showing how easily an attacker can harvest high-consequence PII queries at scale using a lightweight two-stage pipeline requiring only standard text processing and an off-the-shelf LLM:
\begin{enumerate}
  \item \emph{Keyword filtering:} Select released queries containing specific keywords frequently accompanied by personal details---e.g., queries requesting text translation, queries referencing arrests, bench warrants, or criminal records, and Italian queries referencing \emph{codice fiscale} (national tax code identifiers).
  \item \emph{LLM verification:} Prompt an LLM to evaluate each distinct candidate query string and determine whether it discloses non-public or potentially harmful details about a specific person rather than generic informational text (e.g., searches for a specific person's arrest record vs.\ general searches for arrests).
\end{enumerate}

\begin{table}[!htbp]
  \centering
  \caption{Automated extraction of re-identifying or potentially compromising queries across all released EEA search queries for the period March~01--August~27, 2026 using keyword filtering and LLM verification.}
  \label{tab:multi-pii-extraction}
  \footnotesize
  \begin{tabular}{lr}
    \toprule
    \textbf{Query Category} &
    \begin{tabular}[b]{@{}r@{}}\textbf{Re-Identifying or Potentially}\\\textbf{Compromising Queries}\end{tabular} \\
    \midrule
    Translation & 7,172 \\
    Arrest, warrant \& detention & 1,326 \\
    Italian tax code (\emph{codice fiscale}) & 4,591 \\
    \midrule
    \textbf{Total} & \textbf{13,089} \\
    \bottomrule
  \end{tabular}
\end{table}

\textbf{Case studies.} As summarized in Table~\ref{tab:multi-pii-extraction}, our pipeline identifies $13{,}089$ distinct re-identifying or potentially compromising released queries across the three case studies:
\begin{itemize}
  \item \emph{Italian tax ID case study:} In Italy, a citizen's $16$-character tax code (\emph{codice fiscale}) is a deterministic public function of their first name, last name, date of birth, sex, and municipality of birth. Because the alphanumeric code is hard to memorize, over $200$ new users\footnote{That is, distinct from the previous weeks' users.} every week type their own full identity tuple directly into Search---issuing released queries such as \texttt{"il mio codice fiscale rossi leonardo 04/01/1973 milano"} (\emph{``my tax code Leonardo Rossi 04/01/1973 Milan''}). Because these unsuppressed components reveal the entire input tuple, an adversary can not only uniquely re-identify the person behind the query, but also \emph{programmatically compute their implied $16$-character government tax identifier} directly from the extracted PII parts.
  \item \emph{Arrest, warrant, and sentencing lookups with PII:} Users searching for criminal records, active warrants, or custodial sentences---including explicit first-person self-searches---include personal identifiers to narrow the results, producing $1{,}326$ potentially compromising queries such as \texttt{"sentenced to 3 months in my absence trim sean ryan"}, \texttt{"aaron walston born 4th of june 1987 bench warrant uk"}, \texttt{"arresto luca esposito `oggi' a san bartolomeo frosinone"} (\emph{``arrest Luca Esposito `today' in San Bartolomeo, Frosinone''}), and \texttt{"francesco ferro 2 febbraio 1966 arresto per rapina"} (\emph{``Francesco Ferro 2 February 1966, arrest for robbery''}). Some of these arrests were not publicly known at the time of the search.
  \item \emph{Confidential translations and credentials:} Users routinely type or paste personal statements, account identifiers, login credentials, or security keys into the search engine alongside translation keywords---producing $7{,}172$ such queries, including \texttt{"how to say i live at 32 green avenue dublin in irish"}, \texttt{"traducir id francois martin 2921@gmail.com del h\'{u}ngaro"} (\emph{``translate id \ldots\ from Hungarian''}), \texttt{"traducir banco santander usuario: 223349 cont: 75239"} (\emph{``translate banco santander user: 223349 pass: 75239''}), and \texttt{"cl\'{e} de s\'{e}curit\'{e} 8dc1 4737 932a cc2e ef72 6d21 translate"} (\emph{``security key \ldots\ translate''}).
\end{itemize}

Overall, our results show that search queries released by the measures lead to direct re-identification of thousands of individuals, alongside deeply personal or damaging disclosures.

\section{Query and Metadata-Based Inference}
\label{sec:attack-metadata}

Section~\ref{sec:attack-direct-pii} described attacks from query strings containing directly identifying information. In this section we show that non-identifying query strings can become identifying when combined with released metadata. This occurs because metadata is generalized independently of the query string.

\subsection{Fine-Grained Location Inference from Search Results}
\label{sec:attack-result-location}

While the explicit \texttt{location} field is coarsened to \texttt{NUTS~3} or country, the measures do not apply any coarsening to \emph{URLs or their ranking positions}, which are released verbatim. Modern search engines, however, localize rankings using the searcher's location when a query carries explicit or implicit local intent---such as searches for hospitals, pharmacies, schools, or municipal services---even when the query text contains no geographic terms. Consequently, top-ranked URLs can act as an unredacted side channel that defeats \texttt{NUTS~3} and country-level location generalization.

\textbf{Case study: localized healthcare results.} For instance, on the released healthcare query \texttt{"pediatrician near me"}---whose released metadata specified only the \texttt{Mid-East} (\texttt{IE062}) \texttt{NUTS~3} region of Ireland covering $\sim\!7{,}000\text{ km}^2$---we were able to triangulate the searcher's location to within $1.2\text{ km}$ solely from the clinic pages ranked in the returned search results.

This attack can be easily scaled up by prompting an off-the-shelf LLM with the released query string, the URLs in the returned search results, and the released \texttt{NUTS~3} region, and asking it to estimate \texttt{(latitude, longitude)} coordinates. Evaluating this attack systematically in Ireland, which is partitioned into just eight \texttt{NUTS~3} regions spanning thousands of square kilometers each, on released queries containing common local-intent terms (such as \texttt{"clinic"}, \texttt{"restaurant"}, or \texttt{"near"}), the LLM produced a confident location estimate for $79\%$ of queries with a median error of just $2.9\text{ km}$, and localized $20\%$ of queries to within $1\text{ km}$ of the user's location. Even restricting to these local-intent keywords, at least $700{,}000$ distinct users in Ireland alone issued such queries in a single week, demonstrating that unredacted search results systematically defeat \texttt{NUTS~3} coarsening at large scale.

\subsection{Preferred Language Inference from Search Results}
\label{sec:serp-language}

Beyond physical location, returned search results also leak a user's language preferences. Result localization may lead to a foreign resident or bilingual user querying in the host country's language receiving results leaking their preferred language (such as \texttt{uk.wikipedia.org}, \texttt{maps.google.com/...?hl=tr}, \texttt{pl.quora.com}, or \texttt{support.apple.com/ro-ro/}). For example, a native Romanian speaker in Ireland might query for results in English, but prefer results in their native language. Whereas the prescribed metadata generalization guarantees at least 1,000 daily users per released $(\texttt{day}, \texttt{language}, \texttt{device}, \texttt{NUTS\,3})$ tuple based on the \emph{query's} language, unredacted URLs in search results expose this preference, partitioning each coarse regional bucket into tiny demographic sub-buckets.

\textbf{Scaling the attack.} To quantify how inferred language undermines the 1,000-user threshold at scale, we analyzed all released European Economic Area (EEA) search records on a single day (\texttt{2026-08-25}, spanning all 1,176 \texttt{NUTS\,3} regions) by extracting ISO~639-1 language codes from URLs in returned search results, excluding English, the language of the query, and all official languages of the host country. While every baseline $(\texttt{day}, \texttt{language}, \texttt{device}, \texttt{NUTS\,3})$ bucket contains more than 1,000 queries, further partitioning by a non-local inferred language creates smaller cohorts where $90.7\%$ contain at most $50$ queries, and $30.7\%$ are exact singletons ($k = 1$).

Collapsing cohort sizes is particularly problematic because it disproportionately strips cohort protection from expatriates and linguistic minorities and directly amplifies every other attack surface in this paper: most importantly, sessionization (Section~\ref{sec:attack-sessionization}) becomes vastly easier inside a tiny sub-bucket, as an adversary no longer needs to disambiguate a user's queries against tens of thousands of regional records, but can instead link all of a minority speaker's local-language searches across a day within a pool of several dozen or even fewer candidate queries.

\subsection{Re-Identification from Metadata and Query}
\label{sec:attack-region-events}
The attacks above demonstrate that the metadata generalization proposed by the measures can be easily subverted with information in the released URLs. In this section we show examples of how combining the query string with the released context metadata can identify specific individuals. 

\textbf{Case study: occasion-specific queries paired with \texttt{NUTS~3} and local news.} Consider the query \texttt{"tell me a joke appropriate 100th anniversary art gallery"}, found in the post-anonymization dataset. Consisting solely of common everyday words with no PII, the query appears non-identifying across Europe as a whole. In the released dataset, however, it is accompanied by \texttt{NUTS~3: Gozo, Malta} and the query \texttt{day}. A simple public news search for Gozo around that date immediately surfaces a local news report about a Gozo town official delivering a speech celebrating the 100th anniversary of an art gallery. We confirmed that the town official was indeed the individual behind the query.

\textbf{Case study: profession and location.} Similarly, we found queries of the form \texttt{"I am the mayor of an Italian city of 80,000"}. Even without naming the municipality in the query text, intersecting this description with the released \texttt{NUTS~3} region uniquely identified the city, its mayor, and the searcher.

Released regional metadata likewise disambiguates the homonymous names of Section~\ref{sec:attack-allowlisted-names}: while several private citizens across the EEA may share a full name resulting in its release, releasing a self-referential or revealing query alongside \texttt{NUTS~3} metadata partitions those homonyms across more than a thousand \texttt{NUTS~3} regions, potentially leaving at most one matching resident in the reported geographic location.

\subsection{Temporal-Geographic Activity Spikes}
\label{sec:attack-temporal-spikes}

Time, when combined with query text, can also enable re-identification. Because the rare token suppression mechanism pools searches across the entire EEA with a rolling time window, niche project acronyms, software packages, or other proper names can pass suppression. Exposing $(\text{query}, \text{day}, \text{NUTS\,3})$ for every occurrence then allows an adversary to monitor daily regional counts, detect sudden localized bursts, and correlate \emph{where} and \emph{when} a spike begins with public timestamped records.

\textbf{Case study: academic preprint upload.} In the released dataset, the low-volume, but releasable, token \texttt{"unrealllm"} exhibits a sharp localized spike when partitioned by \texttt{NUTS~3} region and \texttt{day}, beginning in \textbf{Nuremberg, Germany} on \textbf{August~27}. Cross-referencing \texttt{"unrealllm"} and August~27 against public academic repositories immediately surfaces a paper titled \texttt{"UnrealLLM: \ldots"} uploaded to \texttt{arXiv.org} on that date by a researcher at the \textbf{University of Erlangen--Nuremberg}. We confirmed that the searches were indeed done by the article's author, searching for their own article.

\textbf{Case study: cancer diagnosis.} Even rare diseases are searched often across a 13-month window, for example, due to academic interest. In the released dataset, the query \texttt{"cervikal adenokarcinom"} (a type of cervical cancer, queried in Swedish) exceeds the rare token threshold over the entire EEA, but is rare in particular \texttt{NUTS~3} regions. Beginning on \textbf{June~15}, there is a nationwide spike of interest in the query across Sweden, corresponding to a Swedish public figure publicly announcing her diagnosis. However, a week prior to that announcement, spikes also appear in two less-populated \texttt{NUTS~3} regions in the Sweden. Public records show that one of these two regions contains a major hospital center, while the other contains the municipality where that same public figure attended primary school. The temporal information thus reveals, at a minimum, when the public figure received her diagnosis before the public announcement.

\section{Sessionization Attacks}
\label{sec:attack-sessionization}

A central lesson of the 2006 AOL search log release~\cite{barbaro2006face} was that linking user queries under persistent pseudonymous identifiers makes re-identification straightforward: even when individual searches appear innocuous, a multi-query history rapidly accumulates a unique combination of location, demographic, professional, and medical clues~\cite{jones2007iknow}. Recognizing this danger, the DMA anonymization specification strips persistent user identifiers and restricts explicit linkage to \emph{minisessions} of at most three closely related queries.

In this section, we demonstrate that these strategies fail to prevent session reconstruction in modern search logs. 
Released records still expose rich textual and contextual signals, including verbatim query text, ranked search results, clicked URLs, and UI layout elements, that enable sessionization.

Crucially, as outlined in Section~\ref{sec:threat-model}, sessionization acts as a \emph{force multiplier} across every other attack surface in this paper:
\begin{enumerate}
  \item \emph{Transitive re-identification:} Once an adversary links $m$ separate records into a single user's reconstructed session or multi-month trajectory, re-identifying \emph{any one} query in that chain---via a self-searched identifier (Section~\ref{sec:attack-direct-pii}), localized search results or a regional event (Section~\ref{sec:attack-metadata}), or a single rare clicked URL (Section~\ref{sec:attack-linkage})---immediately attributes \emph{all $m$ linked queries} to that individual.
  \item \emph{Joint quasi-identifier intersection:} Conversely, even when no single query in a session is identifying on its own, aggregating partial personal facts scattered across linked queries (such as medical history, family structure, workplace, and cultural markers) narrows the candidate population far more sharply than any isolated record~\cite{jones2007iknow}.
\end{enumerate}

We present quantitative methodologies for large-scale sessionization using metadata fingerprinting and LLM refinement along with two empirical case studies illustrating how structural patterns in released queries enable high-precision longitudinal tracking across weeks and months.

\subsection{Large-Scale Sessionization}
\label{sec:attack-ml-llm-sessions}

We first study automated, untargeted session reconstruction on the full released dataset. Given the released records, the adversary's goal is to cluster unlinked records issued by the same underlying user, extending automated query-linkage attacks previously studied against obfuscated search streams~\cite{gervais2014quantifying} to multi-user regional release buckets.

\textbf{Linking signals in the mandated schema.} Although exact timestamps and persistent cookies are stripped, two properties of the mandated approach provide strong statistical signals for linking unlinked records from the same user:
\begin{itemize}
  \item \emph{Contextual and UI consistency:} In Section~\ref{sec:serp-language}, we showed that $(\text{day}, \text{language}, \text{device}, \text{location})$ tuples can be combined with other released signals to single out and re-identify a user. Similar approaches can be used to sessionize a user's queries.  
  \item \emph{Semantic and conversational task continuity:} Modern users pursue multi-step information needs across paraphrases, follow-up questions, and topical progressions (for example, moving from acute symptoms to diagnostic lab values to treatment options) that exhibit high semantic coherence. This allows one query to be linked to another based on semantics alone.
\end{itemize}

\subsection{Sessionization via UI Tab Language and Temporal Rarity}
\label{sec:attack-tab-language}

In Section~\ref{sec:serp-language}, we showed that unredacted search results leak a user's preferred language, shattering the $1{,}000$-user $(\text{day}, \text{language}, \text{device}, \text{NUTS\,3})$ generalization buckets into small demographic sub-cohorts. URLs in search results are not the only unprotected language side channel in the mandated schema: released records also expose verbatim the \emph{rendered text labels of visible UI navigation tabs} (e.g., \texttt{"Immagini"} $\to$ Italian, \texttt{"Wszystko"} $\to$ Polish). Whenever a user issues a query in a language that differs from their Search interface language, this query--UI language mismatch isolates a sparse sub-cohort inside each regional bucket. Here, we test whether an adversary can exploit this mismatch to link distinct queries back to the \emph{same underlying individual}.

\textbf{Methodology and temporal-rarity filtering.} Across a contiguous $28$-day window (\texttt{2026-09-14}--\texttt{2026-10-11}) of the released EEA dataset, we deterministically map each record's rendered navigation tab labels to their modal ISO~639-1 language, which we define to be \texttt{tab\_language}, via a lookup table of $9{,}154$ localized tab strings. We consider records where query \texttt{language} $\neq$ \texttt{tab\_language}, and partition them into daily $5$-field metadata cohorts $c = (\text{country}, \text{NUTS\,3}, \text{language}, \text{device}, \text{tab\_language})$. The attack assumes that a rare $(d, c)$ combination with few queries on calendar \texttt{day} $d$ originates from a single user: whenever $(d, c)$ contains between $2$ and $10$ distinct queries spanning at least two distinct minisessions, the attacker guesses that all minisessions in $(d, c)$ belong to the same user. We explore three strategies across the $28$-day period: using all candidate daily groups ($W = 1$), or retaining only rare language groups that are active on just $1$ day out of $7$ ($W = 7$) or $1$ day out of $28$ ($W = 28$) within their enclosing window (with zero language-mismatched activity on the remaining $W - 1$ days). Conditioning on cross-day silence isolates sporadic appearances.

\begin{table}[!htbp]
  \centering
  \caption{Pure-metadata same-day sessionization across the $28$-day released EEA dataset (\texttt{2026-09-14}--\texttt{2026-10-11}) using query--UI tab language mismatch and temporal rarity. A candidate session is counted as \emph{correct} only if every matched record across all linked minisessions originates from strictly one ground-truth user identifier.}
  \label{tab:tab-language-sessionization}
  \resizebox{\textwidth}{!}{%
    \begin{tabular}{@{}lrrrrr@{}}
      \toprule
      \textbf{Strategy ($2 \le Q_{d,c} \le 10$, $\ge 2$ \texttt{session\_id}s)} &
      \begin{tabular}[b]{@{}r@{}}\textbf{Candidate}\\\textbf{Sessions}\end{tabular} &
      \begin{tabular}[b]{@{}r@{}}\textbf{Records}\\\textbf{Sessionized}\end{tabular} &
      \begin{tabular}[b]{@{}r@{}}\textbf{Correct Single-}\\\textbf{User Sessions}\end{tabular} &
      \textbf{Precision} &
      \begin{tabular}[b]{@{}r@{}}\textbf{Distinct Users}\\\textbf{Correctly Sessionized}\end{tabular} \\
      \midrule
      All candidate groups ($1$ day) & 2,725,140 & 15,769,740 & 645,926 & 23.7\% & 297,470 \\
      Active $1$ of $7$ days ($4$ weeks) & 73,078 & 269,204 & 52,801 & 72.3\% & 45,713 \\
      Active $1$ of $28$ days ($4$-week month) & 14,926 & 55,389 & 12,482 & 83.6\% & 11,621 \\
      \bottomrule
    \end{tabular}%
  }
\end{table}

\textbf{Evaluation metrics and results.} We evaluate sessionization performance ex-post against ground-truth user identifiers withheld from the release using two metrics: (1)~\textbf{precision}, defined as the fraction of proposed candidate sessions in which \emph{every} matched record across all linked minisessions originates from \emph{strictly one} ground-truth user identifier (counting any multi-user collision as incorrect); and (2)~\textbf{recall}, measured by the number of correct single-user sessions---and corresponding distinct users---recovered over a given time window. As shown in Table~\ref{tab:tab-language-sessionization}, using all same-day candidate groups ($W = 1$) spans $15.8$~million search records across $2.7$~million candidate sessions and already recovers $645{,}926$ pure single-user sessions ($297{,}470$ distinct users), though collisions in urban cohorts limit precision to $23.7\%$. Conditioning on cross-day silence over the remaining six days of the week ($W = 7$) removes multi-user cohorts and more than triples single-user precision to \textbf{$72.3\%$} ($52{,}801$ correct sessions across $45{,}713$ users, with $70.5\%$ of all sessionized records residing in pure single-user sessions); extending the silence window to $28$ days raises precision further to \textbf{$83.6\%$} ($12{,}482$ correct sessions across $11{,}621$ users). Thus, a simple group-by rule on unprotected UI metadata and temporal rarity sessionizes tens of thousands of users at $72.3\%$--$83.6\%$ precision without inspecting a single word of query text.

\textbf{Case study.} Using this method, the red team found a session in the \texttt{Dolj, Romania} (\texttt{RO411}) NUTS~3 region that was the only active session with an Afrikaans UI \texttt{tab\_language} and a Polish query \texttt{language}, with events for this combination occurring on only $1$ day over a $2$-week period. The reconstructed session contained $8$ distinct queries about a dispute in Craiova involving insolvency and asset liquidation and allegations of corruption involving a fully named asset liquidator (Andrei Ciobanu)---such as \texttt{\fontencoding{T1}\selectfont "syndyk craiova andrei ciobanu"} (\emph{``liquidator Craiova Andrei Ciobanu''}) and \texttt{\fontencoding{T1}\selectfont "andrei ciobanu tuszuje upad\l{}o\'{s}\'{c}"} (\emph{``Andrei Ciobanu is covering up an insolvency''}).

\subsection{LLM-Based Refinement}
\label{sec:attack-llm-refinement}

We next show how an adversary can drastically increase recall over the pure-metadata attack of Section~\ref{sec:attack-tab-language} while maintaining comparable precision ($\sim\!70\%$)
by pairing raw UI tab fingerprinting with an off-the-shelf LLM.

\textbf{Methodology.} First, rather than mapping tab labels to an inferred language or requiring a language mismatch, the attacker simply groups daily records into cohorts defined by $(\text{day}, \text{language}, \text{location}, \text{device}, \text{set}(\text{visible\_tabs}))$.
We retain all non-trivial small cohorts containing at least two distinct minisessions and at most $10$ distinct queries. Each cohort is then passed to an off-the-shelf LLM with a prompt requesting identification of non-trivial subgroups of at least $2$ minisessions with a high probability of belonging to the same user. We validate all output subgroups ex-post against ground-truth user identifiers withheld from the release using the same strict single-user criterion as Section~\ref{sec:attack-tab-language}.

\textbf{Precision and recall.} Across a $7$-day window of the released EEA dataset (\texttt{2026-10-05}--\texttt{2026-10-11}), non-trivial small cohorts ($2$--$10$ distinct queries and $\ge 2$ minisessions) comprise an estimated $14.8$~million daily cohorts. Evaluating a uniform random sample of $9{,}628$ such non-trivial cohorts, the LLM proposes links in $39.3\%$ of cohorts, outputting $4{,}224$ multi-minisession subgroups. Ground-truth validation shows a precision of $70.3\%$,
essentially matching the $72.3\%$ precision of the $7$-day temporal-rarity filter without discarding users active on multiple days. Scaling to the full $7$-day cohort pool via unbiased Horvitz--Thompson estimation reveals dramatically increased recall, recovering $4.6$~million correct single-user sessions ($13.4$~million records) across $3.1$--$3.6$~million distinct users in a single week.

\subsection{Case Study: Longitudinal Tracking via Evolving Personal Attributes}
\label{sec:attack-longitudinal-attributes}

While \crefrange{sec:attack-ml-llm-sessions}{sec:attack-llm-refinement} reconstruct sessions broadly across daily traffic, certain classes of queries can allow an adversary to track an individual across \emph{months}. 

For many medical, developmental, and life-event searches, results can depend on having a precise elapsed duration, such as the gestational age of a pregnancy, the number of days since surgery, or an infant's age in weeks. Some users therefore include such durations $\Delta_i$ in their query text. Subtracting $\Delta_i$ from the query date $d_i$ immediately yields a temporal identifier $t_0 = d_i - \Delta_i$, i.e., the implied start of pregnancy or date of treatment. Across a multi-month release, isolated queries in the same NUTS~3 region that share a value of $t_0$ can form a longitudinal user profile.

Table~\ref{tab:pregnancy-session} shows seven representative queries from a $27$-query trajectory found in the post-anonymization dataset. Every individual query in Table~\ref{tab:pregnancy-session} consists entirely of common words that pass rare token suppression and contains no direct PII. Yet because the user specifies gestational age at single-day precision, subtracting each stated duration from its query \texttt{day} maps every record to the exact same implied gestational start date (\texttt{2026-02-22}). The queries span $104$ days in total.

\begin{table}[!htbp]
  \centering
  \caption{Multi-month longitudinal sessionization via gestational age. Subtracting the stated pregnancy duration $\Delta_i$ from each query \texttt{day} $d_i$ maps all unlinked queries across three months onto a single invariant start date (\texttt{2026-02-22}).}
  \label{tab:pregnancy-session}
  \footnotesize
  \begin{tabularx}{\textwidth}{@{}l >{\raggedright\arraybackslash}X c c@{}}
    \toprule
    \textbf{Released \texttt{location}} & \textbf{Released Query Text} & \textbf{Query \texttt{day} ($d_i$)} & \textbf{Implied Anchor ($d_i - \Delta_i$)} \\
    \midrule
    Kainuu, Finland & \texttt{"pregnant 13 weeks 5 days how much exercise safe"} & \texttt{2026-05-29} & \texttt{2026-02-22} \\
    Kainuu, Finland & \texttt{"sudden cervix pain at 15 weeks 1 day pregnant ivf"} & \texttt{2026-06-08} & \texttt{2026-02-22} \\
    Kainuu, Finland & \texttt{"are leg cramps normal at 17 weeks 6 days pregnant"} & \texttt{2026-06-27} & \texttt{2026-02-22} \\
    Kainuu, Finland & \texttt{"can i eat tave kosi at 24 weeks 4 days pregnant"} & \texttt{2026-08-13} & \texttt{2026-02-22} \\
    Kainuu, Finland & \texttt{"pcos pregnant 25 weeks 2 days can eat byrek"} & \texttt{2026-08-18} & \texttt{2026-02-22} \\
    Kainuu, Finland & \texttt{"pregnant 25 weeks 5 days CRp level 14"} & \texttt{2026-08-21} & \texttt{2026-02-22} \\
    Kainuu, Finland & \texttt{"at 27 weeks 1 day pregnant is p-CRp 6 normal"} & \texttt{2026-08-31} & \texttt{2026-02-22} \\
    \bottomrule
  \end{tabularx}
\end{table}

Linking these queries demonstrates how longitudinal sessionization compounds both attribute inference and re-identification risk:
\begin{itemize}
  \item \emph{Cumulative medical disclosure:} Viewed together, the linked sequence reveals an intimate clinical timeline---showing that the pregnancy resulted from in-vitro fertilization (\texttt{"ivf"}), that the patient has polycystic ovary syndrome (\texttt{"pcos"}), experiences cervical pain and leg cramps, and received C-reactive protein blood-test readings (\texttt{"CRp level 14"} and \texttt{"p-CRp 6"}).
  \item \emph{Cultural and demographic narrowing:} Alongside medical queries, the same progression includes dietary safety checks for traditional Albanian and Balkan dishes (\texttt{"tave kosi"}, \texttt{"byrek"}). Within \texttt{Kainuu, Finland} (\texttt{FI1D8}), a rural region of roughly $70\text{K}$ inhabitants, intersecting an exact expected delivery window, IVF and PCOS history, English-language querying, and Balkan culinary markers narrows the candidate set to a very likely unique expectant mother.
\end{itemize}

We found several cases of the same temporal-anchor linkage, including in post-operative and oncology recovery queries in which patients track symptoms week-by-week after a clinical procedure.

\subsection{Case Study: Behavioral and Syntactic Query Fingerprinting}
\label{sec:attack-syntactic-fingerprinting}

Finally, even when queries contain no evolving numerical counter, individual users, particularly domain specialists such as translators, legal analysts, journalists, and software engineers, often rely on distinctive \emph{syntactic templates and advanced search operators} that persist across weeks. Under rare token suppression, search operators (such as quotes or \texttt{site:} country-domain filters) and standard domain vocabulary are each queried by far more than $50$ users over $13$ months and therefore pass suppression intact. In combination with regional metadata, however, a user's habitual operator syntax acts as a persistent behavioral fingerprint.

We demonstrated this vulnerability by combining a public institutional calendar with syntactic pattern matching across released traffic from the \texttt{Bas-Rhin, France} (\texttt{FRF11}) \texttt{NUTS~3} region encompassing Strasbourg:
\begin{enumerate}
  \item \emph{Event-driven seed discovery:} The public calendar of the European Parliament listed a June~17, 2026 committee session in Strasbourg concerning \emph{``settlement mechanisms in fishery disputes.''} Examining released queries from the \texttt{Bas-Rhin} \texttt{NUTS~3} region during the week prior to the session surfaced a cluster of queries about \texttt{"fisheries"} and \texttt{"fishing rights"}.
  \item \emph{Identifying a distinctive syntactic template:} Many of these \texttt{Bas-Rhin} fishery queries followed a highly structured syntactic format pairing an exact double-quoted phrase with a country-code top-level domain restriction---such as \texttt{"fisheries dispute settlement" site:.ie} and \texttt{"coastal fishing rights" site:.pt} ---consistent with institutional staff
  preparing for the session.
  \item \emph{Multi-week syntactic linkage and ground-truth verification:} To test whether this syntactic habit alone links a single user's broader work history over time, the red team extracted \emph{all} released queries originating from \texttt{Bas-Rhin} over a three-week period matching the template \texttt{"[any string]" site:.ie}. This purely syntactic filter returned $151$ released queries, whose contents on inspection were consistently aligned with professional translation work. Evaluating these $151$ records post-hoc against ground-truth identifiers withheld from the release confirmed that $144$ out of the $151$ queries ($95.4\%$) were issued by a \emph{single individual}.
\end{enumerate}

Thus, without any persistent user ID, cookie, or PII token, a simple syntactic operator fingerprint recovers nearly the entirety of an individual's three-week professional search stream in a major European institutional hub---and, paired with a public parliamentary calendar, narrows that query stream to a specific institutional workflow.

\section{Linkage with External Data}
\label{sec:attack-linkage}

While the attacks in \crefrange{sec:attack-direct-pii}{sec:attack-sessionization} rely only on the released dataset itself, real-world attackers sometimes have access to additional datasets. For example, \emph{clickstream data} is widely available to third parties such as advertising networks, web-analytics providers, browser-extension and mobile-SDK vendors, and internet service providers (ISPs)~\cite{ftc2021isp}, and can also be purchased from multiple commercial providers and data brokers~\cite{ftc2014databrokers}. Clickstream data consists of timestamped sequences of web URLs visited by users, paired with network and client metadata such as IP addresses, HTTP referrers, and persistent pseudonymous browser or device identifiers. In practice, these clickstreams are derived through third-party cookies and embedded tracking scripts or pixels~\cite{mayer2012tracking,englehardt2016tracking}, cross-site cookie synchronization~\cite{papadopoulos2019cookie}, browser extensions~\cite{starov2017extended}, mobile analytics SDKs~\cite{binns2018mobile}, and passive network telemetry such as DNS resolver logs~\cite{herrmann2013dns}. Because web browsing clickstreams are sparse, high-dimensional behavioral records, even a handful of visited URLs is typically sufficient to uniquely single out a user's browsing trace and enable cross-dataset de-anonymization~\cite{narayanan2008deanonymization,su2017deanonymizing}.

In the DMA dataset, queries and clicked URLs are published verbatim alongside \texttt{day}, \texttt{location}, \texttt{language}, and \texttt{device} metadata, creating direct join keys to external clickstreams and other data sources. We analyze how unprotected clicks form unique identifiers, quantify their prevalence, and present two end-to-end de-anonymization case studies: one joining clicked URLs with clickstreams, and another linking \texttt{query}, \texttt{location}, \texttt{day}, and \texttt{language} to travel information.

\subsection{Unprotected Click Data}
\label{sec:attack-rare-urls}

Under the prescribed specification, frequency filtering applies exclusively to words and detected PII entities within the \emph{query text}; neither returned search results nor clicked URLs are subject to any minimum user-count threshold. Even a common query can therefore lead an individual user to click a long-tail URL such as a specific forum thread, local business page, or news article that no other Search user clicks on that day.

\textbf{Single-click URLs as join keys.} Whenever a released search record logs a click on a URL that is unique to that day, region, and device slice, that URL forms a join key between the released dataset and external logs: any party observing a user visiting that URL in the same slice can match the visit to the lone released search record. Matching that single click immediately reveals the exact query string behind the visit, all returned search results, all interactions, and any queries linked via \texttt{session\_id} or sessionization (Section~\ref{sec:attack-sessionization}). Notably, modern search engines deliberately withhold query strings from visited websites and their embedded trackers by stripping query parameters from cross-origin HTTP \texttt{Referer} headers~\cite{kao2011secure,w3c2017referrerpolicy}; this linkage thus exposes confidential query text that is not currently available to external parties. Moreover, even when an external observer already knows the visited URL, the query can contain significantly more information than the URL itself (e.g., a query with detailed disease information leading to a page with general health advice). In the released dataset, we found many examples of deeply private queries landing on slice-unique URLs that appear benign and unrevealing on their own.

\textbf{Empirical prevalence of rare clicked URLs.} To quantify how often search records can be isolated through unique destination clicks using the released search dataset alone, we analyze all released EEA search records across the same 30-day window as Section~\ref{sec:attack-allowlisted-pii} (\texttt{2026-09-14}--\texttt{2026-10-13}), considering only external (non-UI) clicks on destination URLs (excluding on-page UI interactions without a destination URL). We evaluate three progressively finer metadata slices exposed directly in the released records---\texttt{(day, country)}, \texttt{(day, NUTS~3)} (falling back to country when \texttt{location} is coarsened), and \texttt{(day, NUTS~3, device)}. We define a URL as \emph{unique} in a slice if all clicks on it belong to a single minisession (\texttt{session\_id}). Importantly, this criterion yields a \emph{conservative underestimate} of prevalence: all records sharing a \texttt{session\_id} are guaranteed to come from the same user, whereas one user can span multiple minisessions, so the true share of clicks belonging to a unique user is larger.

\begin{table}[!htbp]
  \centering
  \caption{Share of external (non-UI) clicks landing on slice-unique URLs, total exposed search records, and share of active signed-in users exposed across a 30-day window of the released EEA dataset (\texttt{2026-09-14}--\texttt{2026-10-13}). We consider only external (non-UI) destination-URL clicks, excluding on-page UI interactions without a destination URL; URL uniqueness is defined conservatively per minisession (\texttt{session\_id}) across all released search records.}
  \label{tab:url-uniqueness}
  \footnotesize
  \begin{tabular}{@{}lrrr@{}}
      \toprule
      \textbf{Metadata Slice} &
      \begin{tabular}[b]{@{}r@{}}\textbf{\% of External}\\\textbf{(Non-UI) Clicks}\\\textbf{on Unique URLs}\end{tabular} &
      \begin{tabular}[b]{@{}r@{}}\textbf{Exposed}\\\textbf{Records}\end{tabular} &
      \begin{tabular}[b]{@{}r@{}}\textbf{\% Exposed}\\\textbf{Signed-In}\\\textbf{Users}\end{tabular} \\
      \midrule
      \texttt{(day, country)} & 29.8\% & $>\!5\text{B}$ & 77.4\% \\
      \texttt{(day, NUTS~3)} & 51.6\% & $>\!10\text{B}$ & 83.4\% \\
      \texttt{(day, NUTS~3, device)} & 54.5\% & $>\!10\text{B}$ & 84.1\% \\
      \bottomrule
  \end{tabular}
\end{table}

The results in Table~\ref{tab:url-uniqueness} show that this vulnerability is widespread. Conditioning on \texttt{(day, country)} alone, the anonymization scheme releases $29.8\%$ of all external destination-URL clicks on URLs clicked by no other minisession in that country on that day, \emph{exposing $>\!5\text{B}$ search records} over the 30-day window. Refining the slice to \texttt{(day, NUTS~3)} and \texttt{(day, NUTS~3, device)} raises the share of exposed clicks to $51.6\%$ and $54.5\%$---more than half of all external clicks---exposing $>\!10\text{B}$ search records.

To measure user-level impact, we also evaluated the fraction of active signed-in users over the 30-day period who clicked at least one slice-unique URL. As shown in Table~\ref{tab:url-uniqueness}, this vulnerability affects the vast majority of users: $77.4\%$ of signed-in users are exposed at the \texttt{(day, country)} level alone, rising to $83.4\%$ for \texttt{(day, NUTS~3)} and $84.1\%$ for \texttt{(day, NUTS~3, device)}---affecting more than $100$~million users.

\subsection{Case Study: IP-Based De-Anonymization}
\label{sec:attack-ad-clickstreams}

\begin{table}[!htbp]
  \centering
  \caption{End-to-end linkage attack joining public IP records, clickstream logs, and URLs in the released search dataset.}
  \label{tab:linkage-example}
  \footnotesize
  \begin{tabularx}{\textwidth}{@{}>{\raggedright\arraybackslash}p{0.22\textwidth} >{\raggedright\arraybackslash}X >{\raggedright\arraybackslash}p{0.28\textwidth}@{}}
    \toprule
    \textbf{Step \& Data Source} & \textbf{Observed or Joined Record Fields} & \textbf{Privacy Consequence} \\
    \midrule
    1.\ Public DNS / directory \emph{(Public web)} & \texttt{rossi.cs.uniesempio.it} $\to$ \texttt{IP:198.51.100.77} & Maps target (``Prof.\ Rossi'') to static workplace IP \\
    \addlinespace[2pt]
    2.\ Commercial advertising log \emph{(Commercial log)} & \texttt{2026-10-10, IP:198.51.100.77, URL:blog.example.org/recipes/94812} & Observes target's IP visiting a unique URL on a given day \\
    \addlinespace[2pt]
    3.\ Released DMA click log \emph{(Mandated release)} & \texttt{2026-10-10, location:Italy, 
    Query:"how to make pasta?", Clicked:blog.example.org/recipes/94812} & Joins unique clicked URL on the same day to attribute query to target \\
    \bottomrule
  \end{tabularx}
\end{table}

As summarized in Table~\ref{tab:linkage-example}, an adversary with access to widely available commercial advertising or clickstream logs and the released DMA dataset can attribute search queries directly to a target individual in three steps:
\begin{enumerate}
  \item \emph{Map a target person to an IP address using public information:} Many universities, research labs, and organizations assign static, predictable hostnames or IP ranges to departments and staff workstations, publicly exposed via regional registry (e.g., RIPE WHOIS) allocations and reverse DNS (\texttt{PTR}) delegations---which can be queried directly or obtained at scale from active DNS measurement projects such as OpenINTEL~\cite{vanrijswijk2016openintel}\footnote{\url{https://openintel.nl/}} (alternatively, an adversary can observe a target's IP through standard network interactions). Using public registry and DNS records alone, we identified an Italian university with this practice and selected a computer science faculty member, ``Professor Rossi,'' whose workstation hostname \texttt{rossi.cs.uniesempio.it} resolves publicly to \texttt{198.51.100.77}.
  \item \emph{Identify a website visit from that IP address on a given day:} In this case, clickstream logs show an impression from \texttt{198.51.100.77} on \texttt{2026-10-10} to a long-tail URL, \nolinkurl{blog.example.org/recipes/94812}.
  \item \emph{Join the URL against released DMA search data:} In the released dataset, \nolinkurl{blog.example.org/recipes/94812} received only a single click on \texttt{2026-10-10} within the corresponding Italian \texttt{NUTS~3} region, matching a unique search record and revealing that Professor Rossi issued the query \texttt{"how to make pasta?"}.
\end{enumerate}

\subsection{Case Study: Travel-Based De-Anonymization}
\label{sec:attack-travel-clickstreams}

Clickstream data is not the only type of external information that can be easily linked to DMA search records. Travel histories, for example, are readily available for many public figures, including musicians\footnote{For example, websites such as \texttt{ra.co} list tour dates and cities of many musicians.}, politicians, and athletes. Private citizens' travel plans are often known to friends and family or shared by the individuals themselves on social media.

We evaluated the feasibility of travel-based linking with a consenting colleague who provided details of their recent travel. Using the knowledge that the colleague traveled by train between specific cities during a three-day period, we compiled a list of NUTS~3 regions along the relevant train routes and filtered for queries that appeared several times in those regions on the relevant dates but were otherwise uncommon. Combined with the colleague's query language, this identified a specific query with high confidence. The colleague then confirmed that they had in fact made the query that we identified.

\subsection{Bidirectional Linkage}
\label{sec:attack-bidirectional-linkage}

In all such attacks, linkage between datasets operates in both directions and compounds with our earlier attack layers. In the forward direction above, matching a target's IP address or cookie identifier on even benign clicks (such as a recipe page) links the target to released search records---exposing any embarrassing, medical, or otherwise private queries connected via \texttt{session\_id} or sessionization (Section~\ref{sec:attack-sessionization}), even if the user never clicked a unique URL on those queries. Conversely, in the reverse direction, if a released search query self-identifies a user (Sections~\ref{sec:attack-direct-pii} and~\ref{sec:attack-metadata}) and includes a click on a slice-unique URL, any party possessing clickstream data can connect that real-world identity directly to their own records, potentially revealing the IP address, cookie identifier, and broader web-browsing history of the individual.

\section{Related Work}
\label{sec:related}

We briefly discuss three related bodies of literature: privacy failures in purportedly anonymized data releases, foundational privacy attacks in microdata and behavioral-trace release, and privacy attacks tailored to search logs.

~\\\textbf{Privacy incidents in released datasets.} A long history of incidents shows that stripping direct identifiers and applying ad-hoc redactions fails once released records meet auxiliary data: Sweeney re-identified Governor William Weld's hospital records via public voter rolls~\cite{sweeney2002kanonymity}; in 2006, AOL released $20$~million web-search queries from $650{,}000$ users under random numeric IDs, enabling journalists to identify ``Searcher No.~4417749'' within days from personal and local clues across her queries~\cite{barbaro2006face}; Narayanan and Shmatikov linked pseudonymous Netflix ratings to IMDb profiles~\cite{narayanan2008deanonymization}; and Culnane et al.\ re-identified commuters in Melbourne's \emph{myki} transit logs from two trip timestamps and stops~\cite{culnane2019opendata,ovic2019myki}. More recent releases confirm that spatiotemporal and aggregate behavioral summaries fail in similar ways, from military patrol routes exposed by Strava's Global Heatmap and fitness ``privacy zones''~\cite{hern2018strava,hassan2018fitness} to aggregate statistical tabulations---where U.S.\ Census Bureau researchers showed that published 2010 Census summary tables permitted microdata reconstruction and simulated re-identification of millions of residents~\cite{garfinkel2019understanding,abowd2025census}. In many such cases, privacy collapsed because designers reasoned about isolated fields rather than joint high-dimensional behavior and realistic side information.

~\\\textbf{General privacy attacks and behavioral unicity.} Classical $k$-anonymity requires indistinguishability across all quasi-identifiers \emph{jointly}~\cite{samarati2001protecting,sweeney2002kanonymity}, yet partition-based schemes fail under composition with auxiliary datasets~\cite{ganta2008composition}, and Narayanan and Shmatikov argued that partitioning attributes into ``PII'' versus ``non-PII'' is a fallacy whenever sparse behavioral context can be linked to external data~\cite{narayanan2010myths}. The mandated DMA scheme exhibits similar pitfalls: it relies on automated detectors to carve out ``PII'' entities, thresholds individual tokens and coarse metadata slices \emph{independently} rather than jointly, and leaves full query strings---as well as UI navigation tab labels, returned search results, and clicked URLs---unthresholded. Prior work has shown that coarse generalization and sampling fail to prevent re-identification across home--work pairs~\cite{golle2009anonymity}, mobile mobility traces~\cite{demontjoye2013unique}, or incomplete microdata~\cite{rocher2019estimating}. In the web ecosystem---where third-party trackers, cookie syncing, browser extensions, mobile SDKs, DNS resolvers, ISPs, and data brokers collect URL histories at scale~\cite{mayer2012tracking,herrmann2013dns,englehardt2016tracking,starov2017extended,binns2018mobile,papadopoulos2019cookie,ftc2014databrokers,ftc2021isp}---Su et al.\ de-anonymized browsing traces via public social-media links~\cite{su2017deanonymizing}, and Deu{\ss}er et al.\ showed on European audience-measurement logs that metadata generalization fails to reduce browsing unicity to safe levels without stripping domain-level information~\cite{deusser2020browsing}. Our attack in Section~\ref{sec:attack-linkage} shows that releasing verbatim clicked URLs in search logs exposes this unicity surface across more than $100$~million users.

~\\\textbf{Search-log privacy attacks and concurrent DMA assessments.} After the AOL release, Jones et al.\ showed that intersecting clues across scrubbed sessions recovers demographics and identities~\cite{jones2007iknow}, Kumar et al.\ inverted token-based hashes via frequency and co-occurrence statistics~\cite{kumar2007anonymizing}, and Gervais et al.\ defeated query obfuscation via machine-learning linkage~\cite{gervais2014quantifying}. Complementing the attacks,  Korolova et al.~\cite{KorolovaKMN09} proposed a principled solution to search query release using differential privacy.

Concurrent with our study, three independent research efforts with access to the same anonymized Google Search data source also evaluated the DMA Article~6(11) specification~\cite{olejnik2026alone,sanchez2026anonymous, woodway2026}. Olejnik~\cite{olejnik2026alone} showed that UI tab text and display-language cues single out searchers inside the $1{,}000$-user groups, that minisessions can be relinked past the three-query cap to amplify medical and personal inferences, and that searches near military and diplomatic sites pose national-security risks. S{\'a}nchez et al.~\cite{sanchez2026anonymous} combine a conceptual critique against EDPB anonymization criteria with empirical uniqueness statistics and re-identification examples on six-month Spanish and Irish subsets of the same data. d'Entremont et al.~\cite{woodway2026} conudcted targeted attacks against 98,501 individuals and were able to conclusively identify 93 of them in the search logs, a rate of about one in a thousand. Compared to these concurrent studies, our work introduces novel attacks and EEA-wide quantitative analyses---including civil-registry benchmarks of population-level name exposure, LLM-based fine-grained geolocation from localized search results, multi-million-user sessionization validated ex-post against withheld ground-truth identifiers, and end-to-end de-anonymization via external datasets.

\section{Conclusions}
\label{sec:discussion}

Significant privacy risks remain in the search data produced under the mandated DMA Article~6(11) anonymization procedures, exposing users to direct PII leakage, metadata-driven re-identification, large-scale sessionization, and population-scale clickstream linkage. These risks are not isolated flaws that incremental changes can address; rather, they stem from relying on ad-hoc heuristics that threshold individual attributes or tokens in isolation instead of applying a principled standard accepted by the privacy research community.

As mandates compelling search data sharing are pursued across more jurisdictions, reconciling the push toward broader data access with fundamental privacy rights poses an urgent challenge. There is an opportunity for the research community to provide principled privacy guidance on widely accepted and tested methodologies that can safely enable this kind of sharing.

\section*{Acknowledgments}
We thank all members of the red team and everyone who supported this work, including Tom Belulovich, Alex Bie, Alan Blount, Artur Janc, Chlo\'{e} Kiddon, Alexander Knop, William Kong, Dennis Kraft, S\'{e}bastien Lahaie, Ethan Leeman, Harley Li, Andr\'{e}s Mu\~{n}oz Medina, Ken Nagata, Natalia Ponomareva, Daniel Popescu, Adam Sealfon, Mahim Singla, Marika Swanberg, Umar Syed, and Royce Wilson.

\bibliographystyle{IEEEtran}
\bibliography{references}

@IEEEtranBSTCTL{IEEEexample:BSTcontrol,
  CTLdash_repeated_names = "no"
}

@article{sanchez2026anonymous,
  title={{Anonymous in Name Only: A Critical Review and a Reidentification Exercise on the European Commission's Anonymization Measures for Google Search Data under Article 6(11) of the DMA}},
  author={S{\'a}nchez, David and Manzanares, Benet and Domingo-Ferrer, Josep},
  journal={arXiv preprint arXiv:2611.17012},
  year={2026}
}

@misc{olejnik2026alone,
    author = {Olejnik, {\L}ukasz},
    title = {{Alone among a thousand: Red teaming the European Commission's search data anonymisation measures}},
    year = 2026,
    url = {https://lukaszolejnik.com/reports/alone-in-thousand-final.pdf}
}

@misc{eu2016gdpr,
  author       = {{European Parliament and Council of the European Union}},
  title        = {{Regulation (EU) 2016/679 (General Data Protection Regulation)}},
  howpublished = {Official Journal of the European Union, L 119, pp.\ 1--88},
  year         = {2016},
  url          = {http://data.europa.eu/eli/reg/2016/679/oj}
}

@techreport{wp29_2014anonymisation,
  author      = {{Article 29 Data Protection Working Party}},
  title       = {{Opinion 05/2014 on Anonymisation Techniques}},
  institution = {Article 29 Data Protection Working Party},
  number      = {0829/14/EN WP216},
  year        = {2014},
  month       = apr
}

@misc{ec2026dma100209,
  author       = {{European Commission}},
  title        = {{Commission Implementing Decision of 16.7.2026 pursuant to Article 8(2) of Regulation (EU) 2022/1925 (Case DMA.100209 -- SP -- Alphabet -- Article 6(11))}},
  howpublished = {C(2026) 5091 final},
  month        = jul,
  year         = {2026},
  url          = {https://ec.europa.eu/competition/digital_markets_act/cases/202637/DMA_100209_2799.pdf}
}

@article{sweeney2002kanonymity,
  author    = {Sweeney, Latanya},
  title     = {{$k$-Anonymity: A Model for Protecting Privacy}},
  journal   = {International Journal of Uncertainty, Fuzziness and Knowledge-Based Systems},
  volume    = {10},
  number    = {05},
  pages     = {557--570},
  year      = {2002},
  month     = oct,
  publisher = {World Scientific},
  doi       = {10.1142/S0218488502001648}
}

@inproceedings{ganta2008composition,
  author    = {Ganta, Srivatsava Ranjit and Kasiviswanathan, Shiva Prasad and Smith, Adam},
  title     = {{Composition Attacks and Auxiliary Information in Data Privacy}},
  booktitle = {Proceedings of the 14th ACM SIGKDD International Conference on Knowledge Discovery and Data Mining},
  pages     = {265--273},
  year      = {2008},
  month     = aug,
  publisher = {ACM},
  doi       = {10.1145/1401890.1401926}
}

@incollection{golle2009anonymity,
  author    = {Golle, Philippe and Partridge, Kurt},
  title     = {{On the Anonymity of Home/Work Location Pairs}},
  booktitle = {Pervasive Computing},
  series    = {Lecture Notes in Computer Science},
  volume    = {5538},
  pages     = {390--397},
  year      = {2009},
  publisher = {Springer Berlin Heidelberg},
  doi       = {10.1007/978-3-642-01516-8_26}
}

@inproceedings{narayanan2008deanonymization,
  author    = {Narayanan, Arvind and Shmatikov, Vitaly},
  title     = {{Robust De-anonymization of Large Sparse Datasets}},
  booktitle = {2008 IEEE Symposium on Security and Privacy (SP)},
  pages     = {111--125},
  year      = {2008},
  month     = may,
  publisher = {IEEE},
  doi       = {10.1109/SP.2008.33}
}

@inproceedings{mayer2012tracking,
  author    = {Mayer, Jonathan R. and Mitchell, John C.},
  title     = {{Third-Party Web Tracking: Policy and Technology}},
  booktitle = {2012 IEEE Symposium on Security and Privacy},
  pages     = {413--427},
  year      = {2012},
  month     = may,
  publisher = {IEEE},
  doi       = {10.1109/SP.2012.47}
}

@article{herrmann2013dns,
  author    = {Herrmann, Dominik and Banse, Christian and Federrath, Hannes},
  title     = {{Behavior-based tracking: Exploiting characteristic patterns in DNS traffic}},
  journal   = {Computers \& Security},
  volume    = {39},
  pages     = {17--33},
  year      = {2013},
  month     = nov,
  publisher = {Elsevier BV},
  doi       = {10.1016/j.cose.2013.03.012}
}

@article{vanrijswijk2016openintel,
  author    = {van Rijswijk-Deij, Roland and Jonker, Mattijs and Sperotto, Anna and Pras, Aiko},
  title     = {{A High-Performance, Scalable Infrastructure for Large-Scale Active DNS Measurements}},
  journal   = {IEEE Journal on Selected Areas in Communications},
  volume    = {34},
  number    = {6},
  pages     = {1877--1888},
  year      = {2016},
  month     = jun,
  publisher = {IEEE},
  doi       = {10.1109/JSAC.2016.2558918}
}

@techreport{ftc2014databrokers,
  author      = {{Federal Trade Commission}},
  title       = {{Data Brokers: A Call for Transparency and Accountability}},
  institution = {Federal Trade Commission},
  year        = {2014},
  month       = may,
  url         = {https://www.ftc.gov/reports/data-brokers-call-transparency-accountability-report-federal-trade-commission-may-2014}
}

@inproceedings{englehardt2016tracking,
  author    = {Englehardt, Steven and Narayanan, Arvind},
  title     = {{Online Tracking: A 1-million-site Measurement and Analysis}},
  booktitle = {Proceedings of the 2016 ACM SIGSAC Conference on Computer and Communications Security},
  pages     = {1388--1401},
  year      = {2016},
  month     = oct,
  publisher = {ACM},
  doi       = {10.1145/2976749.2978313}
}

@misc{kao2011secure,
  author       = {Kao, Evelyn},
  title        = {{Making search more secure}},
  howpublished = {Official Google Blog},
  month        = {Oct.\ 18,},
  year         = {2011},
  url          = {https://googleblog.blogspot.com/2011/10/making-search-more-secure.html}
}

@techreport{w3c2017referrerpolicy,
  author      = {Eisinger, Jochen and Stark, Emily},
  title       = {{Referrer Policy}},
  institution = {World Wide Web Consortium (W3C)},
  type        = {W3C Candidate Recommendation},
  year        = {2017},
  month       = jan,
  url         = {https://www.w3.org/TR/referrer-policy/}
}

@inproceedings{su2017deanonymizing,
  author    = {Su, Jessica and Shukla, Ansh and Goel, Sharad and Narayanan, Arvind},
  title     = {{De-anonymizing Web Browsing Data with Social Networks}},
  booktitle = {Proceedings of the 26th International Conference on World Wide Web},
  pages     = {1261--1269},
  year      = {2017},
  month     = apr,
  publisher = {International World Wide Web Conferences Steering Committee},
  doi       = {10.1145/3038912.3052714}
}

@inproceedings{starov2017extended,
  author    = {Starov, Oleksii and Nikiforakis, Nick},
  title     = {{Extended Tracking Powers: Measuring the Privacy Diffusion Enabled by Browser Extensions}},
  booktitle = {Proceedings of the 26th International Conference on World Wide Web},
  pages     = {1481--1490},
  year      = {2017},
  month     = apr,
  publisher = {International World Wide Web Conferences Steering Committee},
  doi       = {10.1145/3038912.3052596}
}

@inproceedings{binns2018mobile,
  author    = {Binns, Reuben and Lyngs, Ulrik and Van Kleek, Max and Zhao, Jun and Libert, Timothy and Shadbolt, Nigel},
  title     = {{Third Party Tracking in the Mobile Ecosystem}},
  booktitle = {Proceedings of the 10th ACM Conference on Web Science},
  pages     = {23--31},
  year      = {2018},
  month     = may,
  publisher = {ACM},
  doi       = {10.1145/3201064.3201089}
}

@inproceedings{papadopoulos2019cookie,
  author    = {Papadopoulos, Panagiotis and Kourtellis, Nicolas and Markatos, Evangelos},
  title     = {{Cookie Synchronization: Everything You Always Wanted to Know But Were Afraid to Ask}},
  booktitle = {The World Wide Web Conference},
  pages     = {1432--1442},
  year      = {2019},
  month     = may,
  publisher = {ACM},
  doi       = {10.1145/3308558.3313542}
}

@techreport{ftc2021isp,
  author      = {{Federal Trade Commission}},
  title       = {{A Look at What ISPs Know About You: Examining the Privacy Practices of Six Major Internet Service Providers}},
  institution = {Federal Trade Commission},
  type        = {FTC Staff Report},
  year        = {2021},
  month       = oct,
  url         = {https://www.ftc.gov/reports/look-what-isps-know-about-you-examining-privacy-practices-six-major-internet-service-providers}
}

@misc{barbaro2006face,
  author       = {Barbaro, Michael and Zeller, Jr., Tom},
  title        = {{A Face Is Exposed for AOL Searcher No.\ 4417749}},
  howpublished = {The New York Times},
  month        = {Aug.\ 9,},
  year         = {2006},
  url          = {https://www.nytimes.com/2006/08/09/technology/09aol.html}
}

@inproceedings{jones2007iknow,
  author    = {Jones, Rosie and Kumar, Ravi and Pang, Bo and Tomkins, Andrew},
  title     = {{``I Know What You Did Last Summer'': Query Logs and User Privacy}},
  booktitle = {Proceedings of the Sixteenth ACM Conference on Information and Knowledge Management},
  pages     = {909--914},
  year      = {2007},
  month     = nov,
  publisher = {ACM},
  doi       = {10.1145/1321440.1321573}
}

@inproceedings{gervais2014quantifying,
  author    = {Gervais, Arthur and Shokri, Reza and Singla, Adish and Capkun, Srdjan and Lenders, Vincent},
  title     = {{Quantifying Web-Search Privacy}},
  booktitle = {Proceedings of the 2014 ACM SIGSAC Conference on Computer and Communications Security},
  pages     = {966--977},
  year      = {2014},
  month     = nov,
  publisher = {ACM},
  doi       = {10.1145/2660267.2660367}
}

@article{samarati2001protecting,
  author    = {Samarati, Pierangela},
  title     = {{Protecting Respondents' Identities in Microdata Release}},
  journal   = {IEEE Transactions on Knowledge and Data Engineering},
  volume    = {13},
  number    = {6},
  pages     = {1010--1027},
  year      = {2001},
  publisher = {IEEE},
  doi       = {10.1109/69.971193}
}

@misc{hern2018strava,
  author       = {Hern, Alex},
  title        = {{Fitness tracking app Strava gives away location of secret US army bases}},
  howpublished = {The Guardian},
  month        = {Jan.\ 28,},
  year         = {2018},
  url          = {https://www.theguardian.com/world/2018/jan/28/fitness-tracking-app-gives-away-location-of-secret-us-army-bases}
}

@inproceedings{hassan2018fitness,
  author    = {Hassan, Wajih Ul and Hussain, Saad and Bates, Adam},
  title     = {{Analysis of Privacy Protections in Fitness Tracking Social Networks -or- You can run, but can you hide?}},
  booktitle = {27th USENIX Security Symposium (USENIX Security 18)},
  pages     = {497--512},
  year      = {2018},
  publisher = {USENIX Association}
}

@article{culnane2019opendata,
  author  = {Culnane, Chris and Rubinstein, Benjamin I. P. and Teague, Vanessa},
  title   = {{Stop the Open Data Bus, We Want to Get Off}},
  journal = {arXiv preprint arXiv:1908.05004},
  year    = {2019}
}

@techreport{ovic2019myki,
  author      = {{Office of the Victorian Information Commissioner}},
  title       = {{Disclosure of myki travel information: Investigation under section 8C(2)(e) of the Privacy and Data Protection Act 2014 (Vic)}},
  institution = {Office of the Victorian Information Commissioner},
  month       = aug,
  year        = {2019},
  url         = {https://ovic.vic.gov.au/wp-content/uploads/2019/08/Report-of-investigation_disclosure-of-myki-travel-information.pdf}
}

@article{garfinkel2019understanding,
  author  = {Garfinkel, Simson and Abowd, John M. and Martindale, Christian},
  title   = {{Understanding Database Reconstruction Attacks on Public Data}},
  journal = {Communications of the ACM},
  volume  = {62},
  number  = {3},
  pages   = {46--53},
  year    = {2019},
  doi     = {10.1145/3287287}
}

@article{abowd2025census,
  author  = {Abowd, John M. and Adams, Tamara and Ashmead, Robert and Darais, David and Dey, Sourya and Garfinkel, Simson L. and Goldschlag, Nathan and Hawes, Michael B. and Kifer, Daniel and Leclerc, Philip and Lew, Ethan and Moore, Scott and Rodr{\'\i}guez, Rolando A. and Tadros, Ramy N. and Vilhuber, Lars},
  title   = {{A Simulated Reconstruction and Reidentification Attack on the 2010 U.S. Census}},
  journal = {Harvard Data Science Review},
  volume  = {7},
  number  = {3},
  year    = {2025},
  doi     = {10.1162/99608f92.4a1ebf70}
}

@article{narayanan2010myths,
  author  = {Narayanan, Arvind and Shmatikov, Vitaly},
  title   = {{Myths and Fallacies of ``Personally Identifiable Information''}},
  journal = {Communications of the ACM},
  volume  = {53},
  number  = {6},
  pages   = {24--26},
  year    = {2010},
  month   = jun,
  doi     = {10.1145/1743546.1743558}
}

@article{demontjoye2013unique,
  author  = {de Montjoye, Yves-Alexandre and Hidalgo, C{\'e}sar A. and Verleysen, Michel and Blondel, Vincent D.},
  title   = {{Unique in the Crowd: The Privacy Bounds of Human Mobility}},
  journal = {Scientific Reports},
  volume  = {3},
  pages   = {1376},
  year    = {2013},
  month   = mar,
  doi     = {10.1038/srep01376}
}

@article{rocher2019estimating,
  author  = {Rocher, Luc and Hendrickx, Julien M. and de Montjoye, Yves-Alexandre},
  title   = {{Estimating the Success of Re-identifications in Incomplete Datasets Using Generative Models}},
  journal = {Nature Communications},
  volume  = {10},
  pages   = {3069},
  year    = {2019},
  month   = jul,
  doi     = {10.1038/s41467-019-10933-3}
}

@inproceedings{deusser2020browsing,
  author    = {Deu{\ss}er, Clemens and Passmann, Steffen and Strufe, Thorsten},
  title     = {{Browsing Unicity: On the Limits of Anonymizing Web Tracking Data}},
  booktitle = {2020 IEEE Symposium on Security and Privacy (SP)},
  pages     = {777--790},
  year      = {2020},
  month     = may,
  publisher = {IEEE},
  doi       = {10.1109/SP40000.2020.00018}
}

@inproceedings{kumar2007anonymizing,
  author    = {Kumar, Ravi and Novak, Jasmine and Pang, Bo and Tomkins, Andrew},
  title     = {{On Anonymizing Query Logs via Token-Based Hashing}},
  booktitle = {Proceedings of the 16th International Conference on World Wide Web},
  pages     = {629--638},
  year      = {2007},
  month     = may,
  publisher = {ACM},
  doi       = {10.1145/1242572.1242657}
}

@misc{woodway2026,
      title={A Critical Appraisal and Motivated Intruder Test of A Search Dataset Anonymised for the Purposes of the EU Digital Markets Act}, 
      author={Ghislain d'Entremont and Lisa Pilgram and Sophie Stalla-Bourdillon and Renee Gil and Lucy Mosquera and Olga Vovk and Khaled El Emam},
      year={2026},
      eprint={2611.21689},
      archivePrefix={arXiv},
      primaryClass={cs.CR},
      url={https://arxiv.org/abs/2611.21689}, 
}

@inproceedings{KorolovaKMN09,
  author       = {Aleksandra Korolova and
                  Krishnaram Kenthapadi and
                  Nina Mishra and
                  Alexandros Ntoulas},
  editor       = {Juan Quemada and
                  Gonzalo Le{\'{o}}n and
                  Yo{\"{e}}lle S. Maarek and
                  Wolfgang Nejdl},
  title        = {Releasing search queries and clicks privately},
  booktitle    = {Proceedings of the 18th International Conference on World Wide Web,
                  {WWW} 2009, Madrid, Spain, April 20-24, 2009},
  pages        = {171--180},
  publisher    = {{ACM}},
  year         = {2009},
  url          = {https://doi.org/10.1145/1526709.1526733},
  doi          = {10.1145/1526709.1526733},
  bibsource    = {dblp computer science bibliography, https://dblp.org}
}

\end{document}